\documentclass{ws-ijmpe}
\usepackage[super,compress]{cite}
\usepackage{graphicx}
\usepackage{url}
\begin{document}

\markboth{R. Forynski for the ALICE Collaboration}{Detector-aware FSE attention networks for particle identification in ALICE Run 3}

\catchline{}{}{}{}{}

\title{Detector-Aware Feature-Set-Embedding Attention Networks for Particle Identification in ALICE Run 3 Pb--Pb Collisions}

\author{Robert Forynski, for the ALICE Collaboration}

\address{University of Derby, Derby, United Kingdom\\
robert.forynski@cern.ch}

\maketitle

\begin{abstract}
Accurate particle identification (PID) is fundamental to the ALICE physics programme, which studies the quark--gluon plasma produced in ultrarelativistic heavy-ion collisions. A simplified Bayesian baseline, which combines TPC and TOF $n_\sigma$ likelihoods with fixed priors, degrades sharply on tracks with incomplete detector information, a common situation in Run 3. We present a detector-aware neural network coupling Feature Set Embedding with group-wise multi-head self-attention: each PID sub-detector is a token, masked when absent, and decision boundaries are learned conditioned on the available detector configuration. Trained on Monte Carlo Run 3 Pb--Pb data at $\sqrt{s_{\mathrm{NN}}}$ = 5.36 TeV to classify pions, kaons, protons and electrons, the model reaches 95.2\% accuracy and 0.986 macro-averaged Area Under the ROC Curve (AUC) on quality-selected tracks, with per-species purities of 0.83--0.96. It improves the F1-score over the simplified Bayesian baseline for all species and remains accurate on TPC-only tracks, where the baseline is least reliable. Exported to the Open Neural Network Exchange (ONNX) format, the model is deployable within the ALICE analysis software for large-scale grid inference. The inclusive TPC and TOF responses in real Run 3 Pb--Pb data are shown for context; a check of the network-classified species against the expected bands is planned.
\end{abstract}


\section{Introduction}\label{sec:1}

A Large Ion Collider Experiment (ALICE) \cite{alice_collaboration_alice_2008} is the Large Hadron Collider (LHC) experiment dedicated to the study of the quark--gluon plasma (QGP), the hot and dense state of strongly interacting matter created in ultrarelativistic heavy-ion collisions \cite{alice_collaboration_alice_2024}. Resolving the properties of the QGP requires accurate particle identification (PID): the ability to assign a species to each reconstructed track. High PID precision over a broad momentum range is one of the defining capabilities of ALICE and underpins a large fraction of its physics output \cite{kalweit_particle_2011}.

\begin{figure}[th]
\centerline{\includegraphics[width=\textwidth]{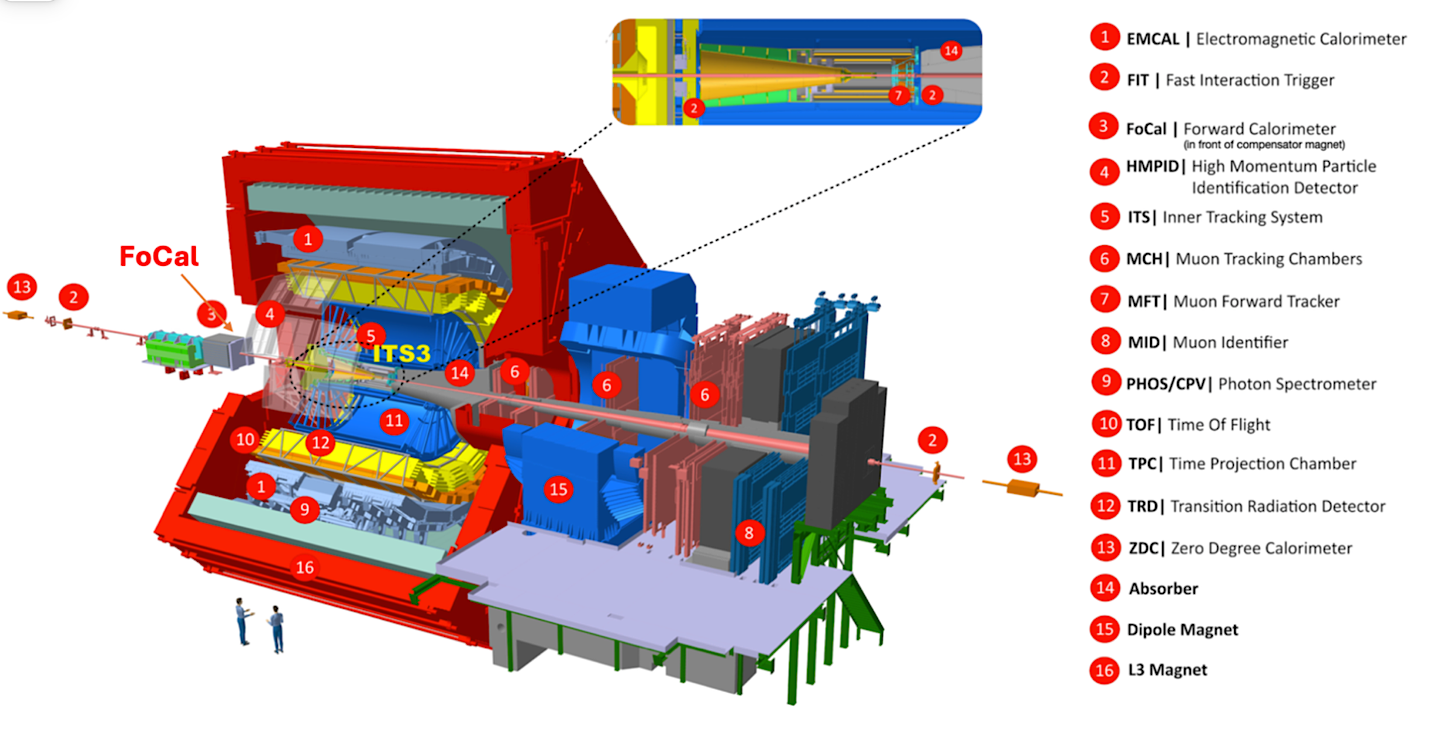}}
\caption{The ALICE detector layout (Run 3 configuration). The sub-detectors used for PID in this work are the central-barrel TPC, TOF, TRD, ITS, EMCal and HMPID; the remaining detectors shown do not enter the present analysis. The ITS3 upgrade planned for Run 4 and the forward FoCal calorimeter, which does not overlap the central barrel, are indicated; neither is used in the present analysis, but ITS3 illustrates the evolving central-barrel layout the method could in principle accommodate. Adapted from Ref.~\protect\refcite{alice_collaboration_alice_2024-1}, \protect\copyright{} 2023 CERN for the benefit of the ALICE Collaboration, CC BY 4.0.}
\label{fig:1}
\end{figure}

\begin{figure}[th]
\centerline{\includegraphics[width=\textwidth]{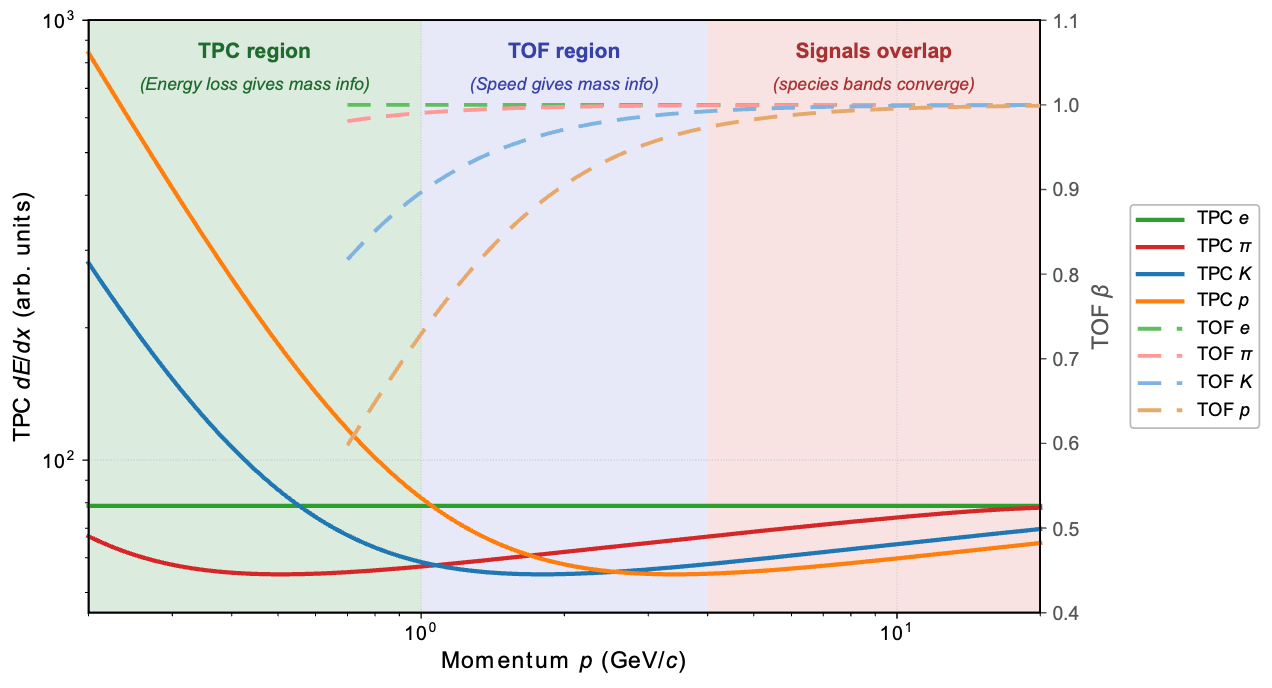}}
\caption{Schematic illustration (not measured) of the complementary TPC d$E$/d$x$ (solid, left axis, arbitrary units) and TOF $\beta$ (dashed, right axis) versus momentum $p$ for e, $\pi$, K and p. Based on ALICE Performance distributions ALI-PERF-577978 (TOF) and ALI-PERF-529714 (TPC).}
\label{fig:2}
\end{figure}

Several ALICE sub-detectors contribute to PID (Fig.~\ref{fig:1}). The Time Projection Chamber (TPC) measures the specific ionisation energy loss d$E$/d$x$ along the track; the Time-of-Flight (TOF) detector measures the particle velocity through its arrival time \cite{williams_particle_2012} (Fig.~\ref{fig:2}); the Transition Radiation Detector (TRD) separates electrons from hadrons \cite{pachmayer_physics_2013} (in this work only its $\chi^2$ and tracklet count are used; see Sec.~\ref{sec:2}); the Inner Tracking System (ITS) provides low-momentum d$E$/d$x$ (not used in this work) and tracking-quality information; and the Electromagnetic Calorimeter (EMCal) and High-Momentum Particle Identification Detector (HMPID) provide further discrimination for selected tracks \cite{trzaska_new_2020} (in this work the EMCal contributes only the extrapolated track position; see Sec.~\ref{sec:2}). The conventional approach expresses each measurement as a deviation $n_\sigma$ from the expected response for a given species and applies rectangular selections. A Bayesian combination of these likelihoods is also available in the O$^2$ (Online--Offline) software framework \cite{eulisse_evolution_2019}, ALICE' s architecture for Run 3 data processing and analysis, but it relies on fixed priors and is reported to degrade when species responses overlap \cite{alice_collaboration_particle_2016}. In this work, the simplified Bayesian baseline (TPC and TOF $n_\sigma$, flat priors; Sec.~\ref{sec:4}) degrades on tracks with incomplete detector information.

For Run 3, ALICE operates in continuous readout and records Pb--Pb collisions at $\sqrt{s_{\mathrm{NN}}}$ = 5.36 TeV in unprecedented numbers. Two features of this setting motivate a machine-learning (ML) approach. First, a single model can exploit correlations between many detector signals that are difficult to encode by hand \cite{chollet_deep_2021,goodfellow_deep_2016}. Second, and more importantly, only a small fraction of tracks are measured by the main PID detectors: in general roughly 8\% of raw tracks carry both TPC and TOF, rising to about 31\% after quality selections \cite{aliceo2group_track_2020}. The traditional combined estimators are most reliable when information from PID detectors is available, but only a small fraction of tracks satisfy this requirement. A method that adapts to the per-track detector configuration --- rather than assuming a fixed input vector --- can therefore extend reliable PID to the majority of the data, and can, in principle, be extended to evolving detector configurations \cite{trzaska_new_2020}.

Building on earlier FSE-with-attention studies \cite{vaswani_attention_2017,grangier_feature_2010}, this work develops a \emph{detector-aware} variant for the four most common central-barrel species (pions, kaons, protons, electrons), trained and benchmarked on Run 3 Pb--Pb simulations and compared with a simplified Bayesian baseline built from the same TPC and TOF $n_\sigma$ values (Sec.~\ref{sec:4}).

\section{Detector-aware FSE attention model}\label{sec:2}

The model handles PID as a single four-class problem over the complete track population, including tracks with missing detector information. Muons are not treated as a separate class, being nearly indistinguishable from pions in the central barrel without dedicated topology information, and tracks of true muons are excluded from the samples (Sec.~\ref{sec:3}). The model' s design follows the Feature Set Embedding paradigm, in which the input is regarded as a set of detector groups rather than a fixed-length vector, and an attention mechanism learns which groups are informative for a given track \cite{grangier_feature_2010}. Standard strategies for incomplete PID data --- discarding tracks that lack a detector, imputing missing signals with mean or sentinel values, or training a separate model or ensemble for each detector combination --- either bias the selected sample or scale poorly as the number of detectors grows \cite{kasak_machine-learning-based_2024}. Masking absent detector groups within a single set-based model avoids discarding tracks and avoids training one model per detector combination, while remaining one deployable network. The mask removes an absent detector' s token from the attention and from the mean pooling, but the imputed sentinel values and the availability flags of absent detectors remain in the input vector and can still influence the tokens of the detectors that are present. Unlike the original Feature Set Embedding formulation \cite{grangier_feature_2010}, which pools masked feature groups without modelling interactions between them, and the imputation- and ensemble-based strategies explored for ALICE PID by Kasak et al. \cite{kasak_machine-learning-based_2024}, the present model applies the group mask directly inside multi-head self-attention and the pooling, so the detector configuration determines which groups exchange information with one another and not only which features enter the final pooled representation.

\begin{figure}[th]
\centerline{\includegraphics[width=\textwidth]{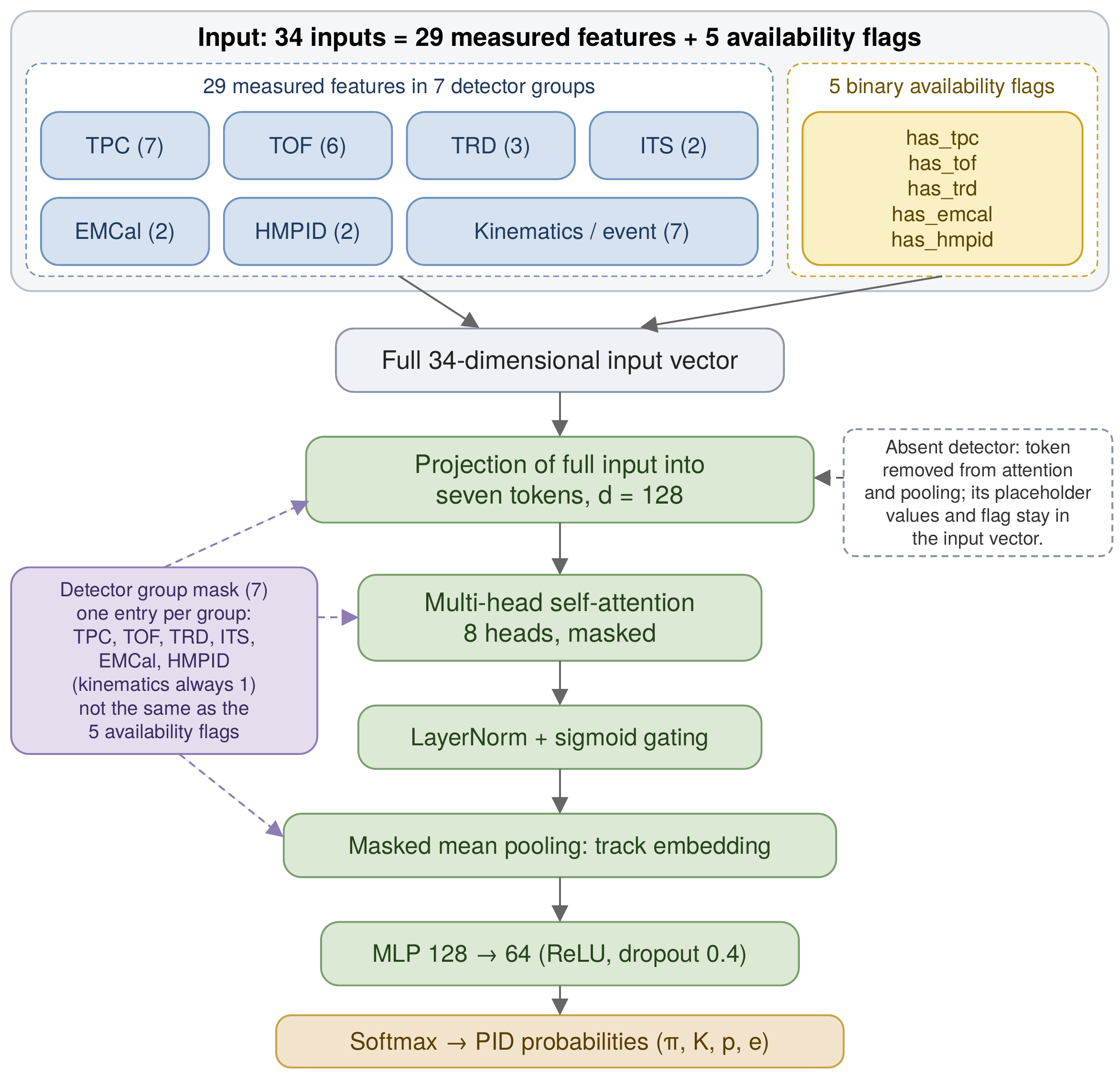}}
\caption{Detector-aware FSE attention architecture. The 34 inputs (29 measured features in seven groups, with counts shown, plus five binary availability flags) form one input vector, which is linearly projected into seven tokens of dimension $d=128$. A separate binary group mask with seven entries removes the tokens of absent detectors from multi-head self-attention and mean pooling; the placeholder values and flags of absent detectors remain in the input vector and can still influence the other tokens. The pooled embedding is classified by an MLP with a softmax over the four species.}
\label{fig:3}
\end{figure}

\textbf{Input representation.} Each track is described by 34 inputs: 29 measured features (7 + 6 + 3 + 2 + 2 + 2 + 7) organised into seven groups (Fig.~\ref{fig:3}) --- TPC (d$E$/d$x$ signal, $n_\sigma$ for the four species, cluster count, $\chi^2$), TOF ($\beta$, mass, four $n_\sigma$), TRD (signal, $\chi^2$, number of tracklets), ITS (cluster count, $\chi^2$), EMCal (track $\eta$, $\phi$ extrapolated to the calorimeter surface), HMPID (Cherenkov signal, Minimum Ionising Particle charge), and a kinematic/event group ($p_{\mathrm T}$, $\eta$, $\phi$, DCA$_{xy}$, DCA$_z$, centrality, $v_z$) --- plus five binary availability flags (TPC, TOF, TRD, EMCal, HMPID). Missing detector values are imputed with detector-appropriate sentinels ($n_\sigma$ $\to$ 999, signals/quantities $\to$ 0), and the five binary availability flags indicate which of TPC, TOF, TRD, EMCal and HMPID measured the track; the flags are part of the 34-dimensional input vector. Separately, a group mask with seven entries, one per detector group, is derived from the same availability information and is used inside the network (see below). The ITS entry is set when the ITS cluster count is at least one (always the case for DPG-selected tracks) and the kinematic/event entry is always set, so these two groups have mask entries but no input flag. The EMCal group contains only the track position extrapolated to the calorimeter surface; no cluster-energy information is used. In the present simulated dataset the TRD signal field and the event centrality take a constant value for all tracks and therefore carry no information, so the TRD group contributes only its $\chi^2$ and number of tracklets; both fields are retained in the input vector to keep the input contract fixed. ``TPC-only'' denotes tracks with a TPC signal and no TOF signal; TRD, EMCal or HMPID information may additionally be present, and the ITS and kinematic/event variables are always inputs. Importantly, the Bayesian PID probabilities are \emph{excluded} from the training features and retained only as an independent comparison baseline, so the network cannot simply reproduce the estimator it is benchmarked against.

\textbf{Group masking and attention.} For every track a binary \emph{group mask} (of length seven) encodes which detector groups actually measured it. The full 34-dimensional input is linearly projected into seven $d=128$ tokens, one per detector group; tokens of groups that did not measure the track are zeroed by the mask. The tokens are therefore learned views of the whole input vector, and the availability flags and imputed values of absent detectors are visible to every present token. The seven group tokens are passed through multi-head self-attention ($h=8$ heads) with the group mask applied to the attention weights, so that absent groups neither contribute tokens to, nor receive information from, the attention. A layer-normalised, sigmoid-gated transformation is then applied per token, and a masked average pooling over present groups produces a single track representation. This is the mechanism through which the network becomes \emph{detector-aware}: the same set of weights realises a different effective classifier for each detector configuration, without training a separate model per configuration. This applies to detector configurations represented in the training sample: an absent detector is handled by masking because the corresponding availability patterns were seen in training. Adding inputs from a detector not present in the training data, such as ITS3, is a different case: the input layer must be extended and the model requires dedicated training and validation before its performance can be established.

\textbf{Classifier and loss.} The pooled representation is processed by two fully connected layers (128 $\to$ 64, ReLU, dropout 0.4) and a softmax over the four species. Because the sample is strongly pion-dominated, the network is trained with a focal loss \cite{mukhoti_calibrating_2020},

\begin{equation}
L = -\alpha\,(1-p_{\mathrm t})^{\gamma}\,\log p_{\mathrm t}\,,\qquad \alpha=0.25,\ \gamma=2.0\,,
\label{eq:focal}
\end{equation}
\noindent where $p_{\mathrm t}$ is the predicted probability of the true class, averaged over the tracks in each batch. A single, class-independent $\alpha$ is used and no class or sample weights are applied, so $\alpha$ only rescales the loss uniformly; the rebalancing towards the rarer kaons, protons and electrons comes from the modulating factor $(1-p_{\mathrm t})^{\gamma}$, which down-weights well-classified, predominantly pion, examples. The model is implemented in JAX/Flax \cite{noauthor_jax_nodate} and optimised with Adam (learning rate $10^{-4}$, gradient-norm clipping at 1.0, batch size 256, at most 100 epochs, early stopping with patience 30 on the test-set accuracy, all chosen via a limited grid search on performance rather than exhaustive tuning). Layer normalisation is used throughout in preference to batch normalisation, whose batch statistics would be dominated by imputed zeros from absent sparse detectors \cite{liao_importance_2016}.

\section{Dataset and preprocessing}\label{sec:3}

The study uses the ALICE Run 3 Pb--Pb Monte Carlo production LHC25f6, anchored to run 544122 of the 2023 Pb--Pb data-taking and reconstructed in the O$^2$ framework; the corresponding real data are taken from the same run (544122) of the LHC23zzh period. Track-level PID features are extracted from the AO2D output by a dedicated O$^2$Physics producer task, PidFeatureExtractor, and written to a flat table; the full sample comprises 3.08 $\times$ $10^{7}$ tracks. Species labels are taken from the Monte Carlo truth (PDG codes mapped to pion, kaon, proton, electron).

We focus on the quality-selected Data Preparation Group (DPG) cuts sample, obtained by applying the standard ALICE DPG track selections: primary-vertex $|v_z|<10$ cm, pseudorapidity $|\eta|<0.8$, $|\mathrm{DCA}_{xy}|<0.105$ cm, $|\mathrm{DCA}_z|<0.12$ cm, at least 70 TPC clusters and at least 3 ITS clusters \cite{aliceo2group_track_2020}.

\begin{figure}[th]
\centerline{\includegraphics[width=\textwidth]{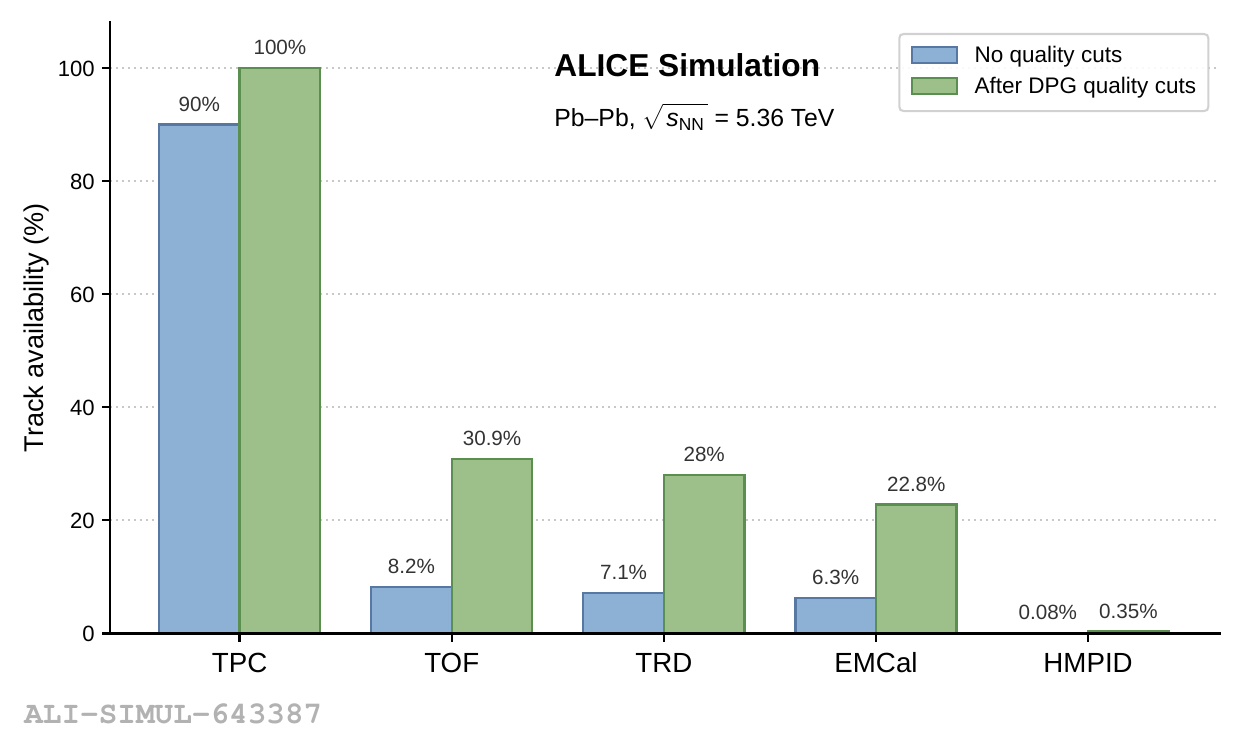}}
\caption{Fraction of tracks with a usable signal from each PID detector, before and after DPG quality cuts (full spectrum). Only the TPC is near-universal; the others are sparse, in part due to their limited $p_{\mathrm T}$ and geometrical acceptance, motivating a model that conditions on the per-track detector configuration. ALICE Performance, ALI-SIMUL-643387.}
\label{fig:4}
\end{figure}

These selections retain global, well-reconstructed tracks for which a meaningful physics measurement can be made. For the full momentum spectrum they reduce the sample to 3.09 $\times$ $10^{6}$ tracks (train/test split 2.47 $\times$ $10^{6}$ / 6.17 $\times$ $10^{5}$, stratified by species, 80/20, made at the level of individual tracks rather than collisions, so tracks from the same collision may appear in both sets). The selected sample is markedly imbalanced --- pions 87.1\%, kaons 7.2\%, protons 4.0\%, electrons 1.7\% --- which motivates the focal loss above (Fig.~\ref{fig:4}). These fractions refer to the four-class sample: tracks whose MC-truth particle is not a pion, kaon, proton or electron (e.g. muons, deuterons) and tracks without a valid MC association are removed from training and testing, which removes 2.6\% of the DPG-selected tracks. Accuracy, purity and efficiency therefore do not account for contamination from the removed categories. In real data no such removal is possible: every selected track is assigned to one of the four classes, so tracks of other species or fakes are necessarily assigned to one of them, and the resulting contamination is not quantified in this work. Results are reported for the full spectrum and for three intervals of total momentum (0.1--1, 0.7--1.5 and 1--3 GeV/$c$). Continuous features are standardised with per-feature scalers fitted on the training set only; sparse-detector features are scaled using present-only statistics so that imputed zeros are preserved. All ML models are trained and evaluated on identical stratified train/test splits and track subsets. The test set was also used to monitor early stopping of the neural networks (Sec.~\ref{sec:2}), so their reported performance is not a fully independent evaluation; the boosted-tree models use a fixed number of trees.

\section{Results}\label{sec:4}

\textbf{Overall performance.} Table~\ref{tab:1} summarises the overall classification accuracy and macro-averaged area under the receiver operating characteristic curve (AUC; one-vs-rest) of the detector-aware FSE attention model on the quality-selected sample, alongside the Bayesian baseline. On the full spectrum the model reaches an accuracy of 95.2\% and a macro AUC of 0.986. Performance is highest at low momentum --- 97.4\% accuracy and 0.993 AUC for 0.1--1 GeV/$c$ --- where the TPC d$E$/d$x$ separation is cleanest and decreases towards higher momentum as the species responses converge, as expected from detector physics. The Bayesian baseline is a simplified naive-Bayes combination implemented in PidFeatureExtractor: for each species, Gaussian likelihoods of the TPC and TOF $n_\sigma$ values are multiplied together with a flat species prior and normalised over the four species. TRD and HMPID are not included, the priors are global rather than momentum-dependent, and tracks with neither detector receive uniform probabilities (assigned to the pion class); it is therefore not the full Bayesian PID \cite{alice_collaboration_particle_2016}. On this strongly pion-dominated sample, where always predicting the majority class already reaches 87.1\% accuracy, ignoring the relative proportions of the species sharply reduces its accuracy, so part of the gap to the network reflects the network implicitly learning how common each species is. A Bayesian estimator with priors approximately proportional to species abundance ($\pi$:K:p:e = 1.00:0.20:0.10:0.05, rather than priors fitted exactly to this sample) was also evaluated on tracks with both TPC and TOF signals. Without the DPG selection ($N=315{,}411$ test tracks) its accuracy is 0.679, compared with 0.548 for flat priors on the same tracks; with the DPG selection ($N=190{,}712$) it is 0.808, compared with 0.587 for flat priors (not computed for TPC-only tracks). This is an improvement over the flat-prior baseline, but it remains below the accuracy of an always-pion classifier on the same DPG subset (0.860, the MC-truth pion fraction) and below the FSE model (0.977). On the DPG TPC+TOF subset its accuracy is 0.850, 0.716 and 0.655 for 0.1--1, 0.7--1.5 and 1--3 GeV/$c$. The comparison is therefore most informative in terms of per-species purity (Table~\ref{tab:2}) and stability across detector configurations (Table~\ref{tab:3}).

\begin{table}[th]
\tbl{Overall accuracy and macro-averaged AUC of the detector-aware FSE attention model on quality-selected (DPG cuts) tracks, compared with the flat-prior Bayesian baseline evaluated on the same tracks. A proportional-prior Bayesian comparison on the TPC+TOF subset is given in Table~\ref{tab:3} and in the text.\label{tab:1}}
{\begin{tabular}{@{}lccc@{}} \toprule
Total momentum $p$ range & FSE accuracy & FSE AUC & Bayesian accuracy \\ \colrule
Full spectrum (0.1--$\infty$) & 0.952 & 0.986 & 0.407 \\
0.1--1 GeV/$c$ & 0.974 & 0.993 & 0.438 \\
0.7--1.5 GeV/$c$ & 0.920 & 0.965 & 0.334 \\
1--3 GeV/$c$ & 0.878 & 0.944 & 0.300 \\ \botrule
\end{tabular}}
\end{table}

\textbf{Per-species efficiency and purity.} Table~\ref{tab:2} reports the efficiency (recall) and purity (precision) per species on the full quality-selected spectrum for the detector-aware model and for the Bayesian baseline evaluated on the same tracks. The neural network improves the F1 score for every species. The gains are largest in purity: the flat-prior Bayesian estimator, applied to a heavily pion-dominated sample, suffers from severe contamination for the rarer species (electron purity 0.026, kaon purity 0.23), whereas the FSE attention model maintains purities of 0.83--0.96 across all four classes while substantially improving efficiency for kaons and pions. Pions and protons are identified with F1 scores of 0.98 and 0.86 respectively; kaons and electrons --- inherently harder in the central barrel --- reach F1 scores of 0.74 and 0.68. In the low-momentum interval pion and proton efficiencies and purities approach 0.99 and 0.98.

\begin{table}[th]
\tbl{Per-species efficiency, purity and F1 score on the full quality-selected spectrum: detector-aware FSE attention model vs.\ the flat-prior Bayesian baseline on the same tracks.\label{tab:2}}
{\begin{tabular}{@{}lcccccc@{}} \toprule
 & \multicolumn{3}{c}{FSE} & \multicolumn{3}{c}{Bayesian} \\ \cline{2-4}\cline{5-7}
Species & Efficiency & Purity & F1 & Efficiency & Purity & F1 \\ \colrule
Pion & 0.991 & 0.961 & 0.975 & 0.384 & 0.962 & 0.549 \\
Kaon & 0.658 & 0.857 & 0.744 & 0.473 & 0.233 & 0.312 \\
Proton & 0.804 & 0.934 & 0.864 & 0.679 & 0.362 & 0.472 \\
Electron & 0.583 & 0.825 & 0.683 & 0.657 & 0.026 & 0.050 \\ \botrule
\end{tabular}}
\end{table}

\textbf{Resilience to detector configuration.} A key advantage of the detector-aware design is its stability when only part of the PID information is available. Table~\ref{tab:3} compares the model and the Bayesian estimator separately for TPC-only and TPC+TOF tracks on the full quality-selected spectrum, with every entry evaluated on the same DPG-selected test tracks ($N=426{,}547$ for TPC-only and 190,712 for TPC+TOF; both configurations are defined in Sec.~\ref{sec:2}). For reference, an always-pion classifier reaches 0.876 and 0.860 on these two subsets (the MC-truth pion fractions). The Bayesian accuracy collapses for TPC-only tracks (0.33) and is higher, but still low, on tracks that also have a TOF signal (0.59). The neural network, by contrast, already classifies TPC-only tracks at 0.94 accuracy and reaches 0.98 on tracks that also have TOF --- so it delivers reliable PID across the whole track population, not only on the minority with complete information. This is the practical advantage of conditioning the classifier on the detector mask rather than assuming a fixed input. Both configurations are well represented in the training sample.

\begin{table}[th]
\tbl{Accuracy by detector configuration on the full quality-selected spectrum. The detector-aware model remains accurate on TPC-only tracks, where the Bayesian estimator is least reliable. The Bayesian estimator using priors proportional to the class distributions was evaluated only on TPC+TOF tracks.\label{tab:3}}
{\begin{tabular}{@{}lcc@{}} \toprule
Classifier & TPC-only & TPC+TOF \\ \colrule
FSE & 0.941 & 0.977 \\
Bayesian (flat priors) & 0.326 & 0.587 \\
Bayesian (class-proportional priors) & Not computed & 0.808 \\ \botrule
\end{tabular}}
\end{table}

\textbf{Comparison with other ML models.} Table~\ref{tab:4} compares the detector-aware model on the full quality-selected spectrum with three widely used alternatives, trained and evaluated on the same tracks and receiving the same 34 inputs, including the five availability flags: a deep feed-forward neural network (DNN) on the imputed feature vector, and two gradient-boosted decision-tree models --- XGBoost \cite{chen_xgboost_2016}, the de facto boosted-tree baseline for ALICE ML analyses \cite{innocenti_common_2018}, and LightGBM \cite{ke_lightgbm_2017}. All four far exceed the flat-prior Bayesian baseline and are mutually comparable, with differences of at most $10^{-3}$ in accuracy and macro AUC and up to 7 $\times$ $10^{-3}$ in macro F1. Each model was trained once (single seed), so no run-to-run uncertainty is available and these differences should not be read as a ranking; the binomial uncertainty from the finite test sample alone is $\approx$3 $\times$ $10^{-4}$ on the accuracy. XGBoost and the DNN are marginally ahead in accuracy (0.953 against 0.952) and XGBoost in macro F1 (0.824 against 0.817), while the FSE attention model tends to favour purity over efficiency and is particularly competitive on the harder electron channel. Split by detector configuration, the accuracies of FSE, DNN, LightGBM and XGBoost are 0.941, 0.942, 0.941 and 0.942 for TPC-only tracks and 0.977, 0.978, 0.977 and 0.979 for TPC+TOF tracks, respectively. These results do not show that masked attention improves performance beyond what the same inputs and availability flags provide to a conventional model. The distinction of the detector-aware model is architectural: the boosted-tree and feed-forward models require a fixed-length input and so depend on imputing the signals of absent detectors (here supplemented by the availability flags), or on a separate model per detector configuration \cite{kasak_machine-learning-based_2024}, whereas the detector-aware network conditions directly on the per-track detector mask and is deployed as a single ONNX (Open Neural Network Exchange) model across every configuration --- including the incomplete-information tracks that dominate the sample \cite{noauthor_onnx_nodate,karwowska_particle_2024-1}.

\begin{table}[th]
\tbl{Classification performance on the full quality-selected (DPG cuts) spectrum for the detector-aware FSE attention model and three common ML baselines, trained and evaluated on the same tracks. All four greatly exceed the flat-prior Bayesian baseline (accuracy 0.407, Table~\ref{tab:1}) and are mutually comparable; differences are of order $10^{-3}$ (single training run each).\label{tab:4}}
{\begin{tabular}{@{}lccc@{}} \toprule
Model & Accuracy & Macro AUC & Macro F1 \\ \colrule
DNN & 0.953 & 0.986 & 0.818 \\
LightGBM & 0.952 & 0.986 & 0.818 \\
XGBoost & 0.953 & 0.987 & 0.824 \\
FSE & 0.952 & 0.986 & 0.817 \\ \botrule
\end{tabular}}
\end{table}

\begin{figure}[th]
\centerline{\includegraphics[width=\textwidth]{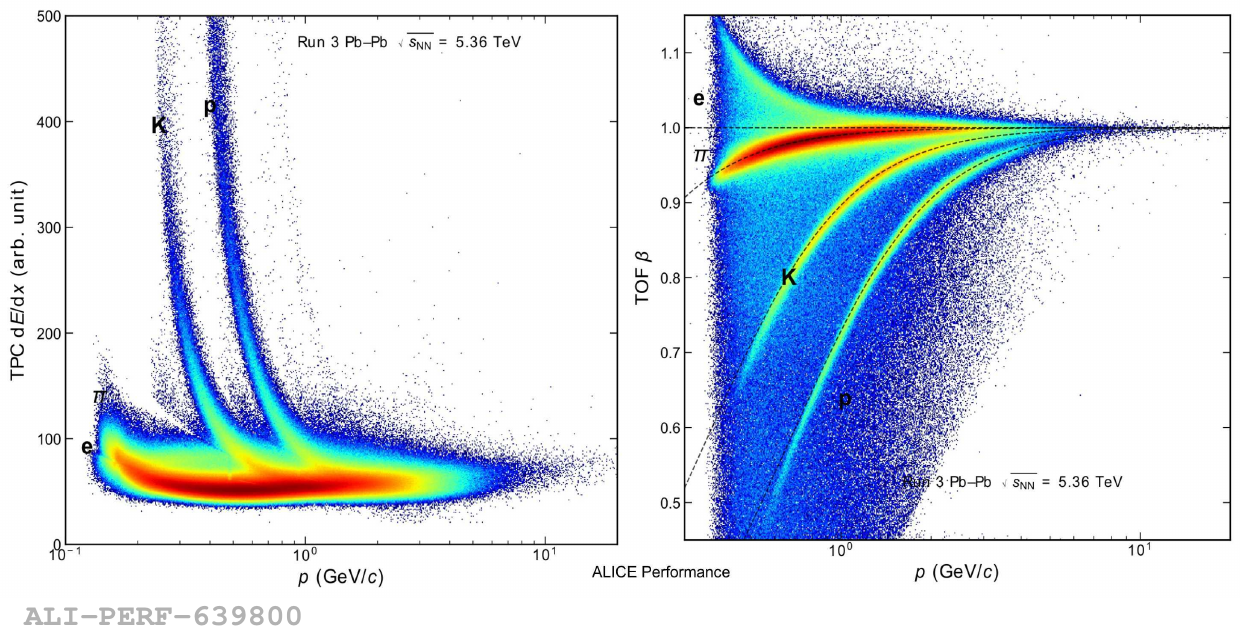}}
\caption{PID on real Run 3 Pb--Pb data (LHC23zzh, run 544122). The inclusive TPC specific energy loss d$E$/d$x$ (left) and TOF velocity $\beta$ (right) are shown versus momentum; labels mark the expected e, $\pi$, K and p bands, and the dashed curves show $\beta=p/\sqrt{p^2+m^2}$. The distributions are inclusive and independent of the network predictions. ALICE Performance, ALI-PERF-639800.}
\label{fig:5}
\end{figure}

\textbf{Application to real data.} Beyond Monte Carlo, the trained model has been applied to real Run 3 Pb--Pb data (LHC23zzh, run 544122; of order $10^{7}$ tracks). Fig.~\ref{fig:5} shows the inclusive TPC d$E$/d$x$ and TOF $\beta$ distributions of these tracks versus momentum, with labels marking the expected e, $\pi$, K and p bands. These are detector measurements and do not depend on the network predictions, so the figure shows the data to which the model is applied but does not test the model. A consistency check, showing the same distributions separately for tracks classified by the network as $\pi$, K, p and e, is planned. Since d$E$/d$x$ and $\beta$ are themselves model inputs, such a check would be a consistency check and not an independent demonstration that the network generalises from simulation to data. Real data carry no Monte Carlo truth label, so any such check is necessarily limited to physics-consistency observables rather than accuracy, efficiency or purity, which are reported only on simulation throughout this work. A domain-adaptation extension that formally aligns the simulation and experimental feature distributions is in development to further improve consistency on real data \cite{farahani_brief_2021}.

\section{Deployment in O$^2$Physics}\label{sec:5}

\begin{figure}[th]
\centerline{\includegraphics[width=0.9\textwidth]{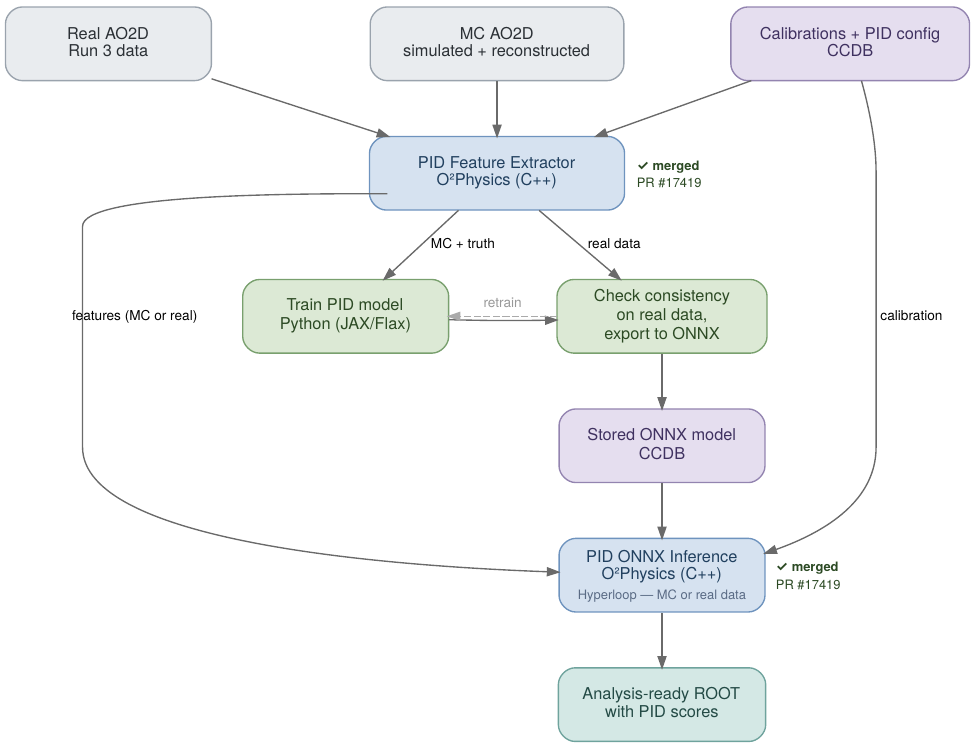}}
\caption{PID machine-learning workflow within the O$^2$Physics framework.}
\label{fig:6}
\end{figure}

An important practical requirement is that the model can be used at production scale within the existing ALICE analysis infrastructure (Fig.~\ref{fig:6}). After training in Python, the network is exported to the ONNX interchange format, which decouples the training framework from the C++ analysis environment. The deployed model is the one trained on the full-spectrum DPG-selected sample; it is compact (565,157 bytes, $\approx$1.4 $\times$ $10^{5}$ parameters), with the feature standardisation included in the exported graph. The ONNX model is uploaded to the ALICE Condition and Calibration Database (CCDB) at \texttt{Users/r/rforynsk/PidFeatureExtractor/model}, from which it is retrieved automatically by analysis jobs running on the worldwide LHC computing GRID. Inference is performed in C++ via ONNX Runtime through the O$^2$Physics machine learning inference task, which provides the wrapper classes for loading and applying ONNX PID models \cite{noauthor_onnx_nodate,aliceo2group_home_2020}. In this way the network can be evaluated transparently over the very large derived datasets processed by the ALICE Hyperloop analysis trains, requiring no change to user analysis code beyond requesting the ML PID columns \cite{quishpe_hyperloop_2021}. Because the model accepts the full track population --- including detector-incomplete tracks --- it can be applied uniformly across an analysis rather than only to the subset with complete PID information. The model training and benchmarking code used in this work is publicly available \cite{forynski_detector-aware_2026}. The feature-extraction and inference stages have been merged into the O$^2$Physics framework as two tasks, PidFeatureExtractor and PidOnnxInference, providing a complete, production-ready pipeline from AO2D input to ONNX-based PID prediction \cite{robert_forynski_pid_nodate}.

\section{Summary and outlook}\label{sec:6}

We have presented a detector-aware Feature-Set-Embedding attention network for particle identification in ALICE Run 3 Pb--Pb collisions. By representing each PID sub-detector as a maskable token and combining the tokens with group-wise multi-head self-attention, the model classifies pions, kaons, protons and electrons across the full track population, including the majority of tracks that lack complete detector information. On quality-selected tracks it reaches 95.2\% accuracy and 0.986 macro AUC, improving on the simplified Bayesian baseline (flat priors, TPC and TOF $n_\sigma$ only) in per-species F1-score, with large purity gains for the rarer species and remaining accurate on TPC-only tracks where the simplified Bayesian baseline is unreliable. The model is exported to ONNX and is directly deployable for large-scale inference through the O$^2$Physics machine learning inference task on the GRID and Hyperloop. Inclusive TPC and TOF distributions of real Run 3 data are shown, and a consistency check on network-classified species is planned.

The detector-aware design also looks beyond Run 3. Because the architecture conditions on which detectors are present rather than assuming a fixed input, it extends naturally to evolving detector configurations. The configuration foreseen for Run 4 --- which adds the ITS3 detector \cite{alice_collaboration_alice_2024-1} and retires part of the current central-barrel instrumentation --- is precisely the kind of reconfiguration it is intended to accommodate: detectors that are absent in a given configuration but were present in training can be handled by masking, whereas a new detector would be added as a further token and would require retraining and validation on simulation of that configuration. No performance claim can be made until this is done. The identification power provided by any retired detectors would need to be recovered from the remaining and upgraded systems. The forward FoCal calorimeter shown in Fig.~\ref{fig:1}, also planned for Run 4 \cite{alice_collaboration_alice_2024-1}, lies at forward rapidity and does not overlap the central barrel, so it does not enter this discussion.

The present study has several limitations. Species labels come from Monte Carlo truth, so any mismatch between simulated and real detector response can affect the learned boundaries; the model has not been tested on detector configurations or particle species outside those considered here; and probability calibration and the interpretability of the learned attention weights have not been separately quantified. The Bayesian reference is a simplified Gaussian-likelihood combination with momentum-independent priors, not the full ALICE Bayesian PID \cite{alice_collaboration_particle_2016}. The train/test split is made at track level and the test set was also used to select the best training epoch, so the quoted performance may be optimistic; the size of this bias has not been quantified, and an independent performance evaluation, preferably on collisions kept separate from the training sample, remains necessary. Tracks of other species are excluded from training and testing, whereas in real data every track is assigned to one of the four classes. Finally, in the present dataset the TRD signal and the event centrality are constant placeholders, so the TRD group contributes only its $\chi^2$ and tracklet count, and the benefit of the additional detector groups (TRD, EMCal, HMPID) over the TPC and TOF inputs was not evaluated; this will be revisited with larger samples in which these quantities are populated. An independent validation on real data, using samples identified without reference to Monte Carlo truth (for example, V0 decay daughters: K$^0_{\mathrm S}$ and $\Lambda$ decays and photon conversions), is planned.

Future work will extend the architecture with unsupervised domain adaptation to further align the simulation and experimental feature distributions, improve identification of the harder kaon and electron channels, and make more effective use of the low-density sub-detector information, including the TRD signal and event centrality once these are populated in the training samples. The contribution of individual components (masked attention, focal loss, number of heads) will be quantified through targeted component tests and multi-seed variance analysis, complementing the single-seed comparison in Table~\ref{tab:4}. A natural next test is robustness to detector configurations not represented in training, in particular whether providing the availability mask to the network gives more graceful degradation than fixed-input models when the detector-availability pattern shifts. Finally, the PidFeatureExtractor and PidOnnxInference tasks have been merged into O$^2$Physics, supporting user-selectable detector groups, momentum ranges, and track-quality (DPG) selections, and are runnable both in local analyses and at scale on the Hyperloop trains \cite{robert_forynski_pid_nodate}; production-quality models trained on the latest Run 3 datasets will be made available through the CCDB for general use within ALICE analyses.

\section*{Acknowledgements}

This work was supported by the UK Research and Innovation (UKRI) Science and Technology Facilities Council (STFC) [grant ST/Y509322/1] through a doctoral studentship at the University of Derby.

{\raggedright
\bibliographystyle{ws-ijmpe}
\bibliography{refs}}

\begin{thebibliography}{10}

\bibitem{alice_collaboration_alice_2008}
{ALICE Collaboration}, {\em Journal of Instrumentation} {\bf 3}  (2008)
  S08002.

\bibitem{alice_collaboration_alice_2024}
{ALICE Collaboration}, {\em The European Physical Journal C} {\bf 84} (August
  2024)   813, arXiv:2211.04384 [nucl-ex].

\bibitem{kalweit_particle_2011}
A.~Kalweit and {ALICE Collaboration}, {\em Journal of Physics G: Nuclear and
  Particle Physics} {\bf 38} (November 2011)   124073.

\bibitem{williams_particle_2012}
M.~C.~S. Williams, {\em Journal of Physics G: Nuclear and Particle Physics}
  {\bf 39} (October 2012)   123001.

\bibitem{pachmayer_physics_2013}
Y.~Pachmayer, {\em Nuclear Instruments and Methods in Physics Research Section
  A: Accelerators, Spectrometers, Detectors and Associated Equipment} {\bf 706}
  (April 2013) 6.

\bibitem{trzaska_new_2020}
W.~H. Trzaska, {\em Nuclear Instruments and Methods in Physics Research Section
  A: Accelerators, Spectrometers, Detectors and Associated Equipment} {\bf 958}
  (April 2020)   162116.

\bibitem{eulisse_evolution_2019}
G.~Eulisse, P.~Konopka, M.~Krzewicki, M.~Richter, D.~Rohr and S.~Wenzel, {\em
  EPJ Web of Conferences} {\bf 214}  (2019)   05010.

\bibitem{alice_collaboration_particle_2016}
{ALICE Collaboration}, {\em The European Physical Journal Plus} {\bf 131} (May
  2016)   168, arXiv:1602.01392 [physics.data-an].

\bibitem{alice_collaboration_alice_2024-1}
{ALICE Collaboration}, {\em Journal of Instrumentation} {\bf 19} (May 2024)
  P05062, arXiv:2302.01238 [physics.ins-det].

\bibitem{chollet_deep_2021}
F.~Chollet, {\em Deep {Learning} with {Python}, {Second} {Edition}} (Simon and
  Schuster, December 2021).

\bibitem{goodfellow_deep_2016}
I.~Goodfellow, Y.~Bengio and A.~Courville, {\em Deep {Learning}} (MIT Press,
  Cambridge, MA, 2016).
\newblock \url{https://www.deeplearningbook.org}.

\bibitem{aliceo2group_track_2020}
AliceO2Group, { Track selection and propagation {\textperiodcentered} {ALICE}
  {O2} {Analysis} {Framework} {Documentation}}
  \url{https://aliceo2group.github.io/analysis-framework/docs/analysis-tools/TrackSelection.html}
  (July, 2020).

\bibitem{vaswani_attention_2017}
A.~Vaswani, N.~Shazeer, N.~Parmar, J.~Uszkoreit, L.~Jones, A.~N. Gomez,
  {\L}.~Kaiser and I.~Polosukhin, { Attention is {All} you {Need}}, in {\em
  Advances in {Neural} {Information} {Processing} {Systems}\/},  (Curran
  Associates, Inc., 2017).

\bibitem{grangier_feature_2010}
D.~Grangier and I.~Melvin, { Feature {Set} {Embedding} for {Incomplete}
  {Data}}, in {\em Advances in {Neural} {Information} {Processing}
  {Systems}\/},  (Curran Associates, Inc., 2010).

\bibitem{kasak_machine-learning-based_2024}
M.~Kasak, K.~Deja, M.~Karwowska, M.~Jakubowska, {\L}.~Graczykowski and
  M.~Janik, {\em The European Physical Journal C} {\bf 84} (July 2024)   691.

\bibitem{mukhoti_calibrating_2020}
J.~Mukhoti, V.~Kulharia, A.~Sanyal, S.~Golodetz, P.~Torr and P.~Dokania, {
  Calibrating {Deep} {Neural} {Networks} using {Focal} {Loss}}, in {\em
  Advances in {Neural} {Information} {Processing} {Systems}\/},  (Curran
  Associates, Inc., 2020), pp. 15288--15299.

\bibitem{noauthor_jax_nodate}
{ {JAX}: {High} performance array computing --- {JAX} documentation}
  \url{https://docs.jax.dev/en/latest/#}.

\bibitem{liao_importance_2016}
Z.~Liao and G.~Carneiro, { On the importance of normalisation layers in deep
  learning with piecewise linear activation units}, in {\em 2016 {IEEE}
  {Winter} {Conference} on {Applications} of {Computer} {Vision} ({WACV})\/},
  (March 2016), pp. 1--8.

\bibitem{chen_xgboost_2016}
T.~Chen and C.~Guestrin, { {XGBoost}: {A} {Scalable} {Tree} {Boosting}
  {System}}, in {\em Proceedings of the 22nd {ACM} {SIGKDD} {International}
  {Conference} on {Knowledge} {Discovery} and {Data} {Mining}\/},  (Association
  for Computing Machinery, New York, NY, USA, August 2016), pp. 785--794.

\bibitem{innocenti_common_2018}
G.~M. Innocenti, {\em Common framework for {ML} analysis in {ALICE}}, tech.
  rep., CERN (December 2018).
\newblock \url{https://indico.cern.ch/event/766450/}.

\bibitem{ke_lightgbm_2017}
G.~Ke, Q.~Meng, T.~Finley, T.~Wang, W.~Chen, W.~Ma, Q.~Ye and T.-Y. Liu, {
  {LightGBM}: {A} {Highly} {Efficient} {Gradient} {Boosting} {Decision}
  {Tree}}, in {\em Advances in {Neural} {Information} {Processing}
  {Systems}\/},  (Curran Associates, Inc., 2017).

\bibitem{noauthor_onnx_nodate}
{ {ONNX} {\textbar} {Home}} \url{https://onnx.ai/}.

\bibitem{karwowska_particle_2024-1}
M.~Karwowska, M.~Jakubowska, {\L}.~Graczykowski, K.~Deja and M.~Kasak, {\em EPJ
  Web of Conferences} {\bf 295}  (2024)   09029.

\bibitem{farahani_brief_2021}
A.~Farahani, S.~Voghoei, K.~Rasheed and H.~R. Arabnia, { A {Brief} {Review} of
  {Domain} {Adaptation}}, in {\em Advances in {Data} {Science} and
  {Information} {Engineering}\/},  eds. R.~Stahlbock, G.~M. Weiss,
  M.~Abou-Nasr, C.-Y. Yang, H.~R. Arabnia and L.~Deligiannidis (Springer
  International Publishing, Cham, 2021), pp. 877--894.

\bibitem{aliceo2group_home_2020}
AliceO2Group, { Home {\textperiodcentered} {ALICE} {O2} {Analysis} {Framework}
  {Documentation}}
  \url{https://aliceo2group.github.io/analysis-framework/docs/} (July, 2020).

\bibitem{quishpe_hyperloop_2021}
R.~Quishpe, J.~F. Grosse-Oetringhaus, R.~Cruceru and C.~Grigoras, Hyperloop --
  {The} {ALICE} analysis train system for {Run} 3 (September 2021),
  arXiv:2109.09594 [physics.ins-det].

\bibitem{forynski_detector-aware_2026}
R.~Forynski, { Detector-{Aware} {Feature}-{Set}-{Embedding} {Attention}
  {Networks} for {Particle} {Identification} in {ALICE} {Run} 3}
  \url{https://github.com/forynski/fse-detector-aware-pid},  (2026), Commit:
  fab64a4837bf64639ab32cc943a952f3c2e64e65.

\bibitem{robert_forynski_pid_nodate}
{Robert Forynski}, { {PID} {Feature} {Extractor} and {ONNX} {Inference}}
  \url{https://github.com/AliceO2Group/O2Physics/tree/master/Tools/PIDFeatureExtractor}.

\end{thebibliography}

\end{document}